\documentclass[conference,10pt,letterpaper]{IEEEtran}
\usepackage{dac-mcm}
\usepackage{soul}
\usepackage{enumitem}
\newcommand{\IPEABaselineRate}{53.39\%}
\newcommand{\IPEAAttackRate}{94.56\%}
\newcommand{\IPEATotalExcess}{\ensuremath{41.2\pp}}
\newcommand{\IPEAIdleRate}{85.58\%}

\newcommand{\HWWaitRate}{31.66\%}
\newcommand{\HWInjectedRate}{35.22\%}
\newcommand{\HWRepairedRate}{23.00\%}

\newcommand{\HWBackend}{ibm\_fez}

\newcommand{\HWTimingResidual}{0 ticks across native anchors}

\title{HollowReset: Semantics-Preserving Attacks on Dynamic Qubit-Reuse Compilers}
\author{\IEEEauthorblockN{Ben Dong}
\IEEEauthorblockA{\textit{University of California, Merced}\\
Merced, CA, USA\\
cdong12@ucmerced.edu}
\and
\IEEEauthorblockN{Anan Zhou}
\IEEEauthorblockA{\textit{Lehigh University}\\
Bethlehem, PA, USA\\
anz525@lehigh.edu}
\and
\IEEEauthorblockN{Yuntao Liu}
\IEEEauthorblockA{\textit{Lehigh University}\\
Bethlehem, PA, USA\\
yule24@lehigh.edu}
\and
\IEEEauthorblockN{Qian Wang}
\IEEEauthorblockA{\textit{University of California, Merced}\\
Merced, CA, USA
\\ qianwang@ucmerced.edu
}}
\begin{document}
\maketitle
\thispagestyle{plain}\pagestyle{plain}
\begin{abstract}
Dynamic quantum circuits rely on mid-circuit measurement and classical feed-forward to recycle physical qubits mid-execution. Users who delegate this optimization to an untrusted compiler typically validate the compiled binary through noiseless output-equivalence checking. We show that a malicious quantum compiler can exploit this verification boundary to preserve ideal circuit correctness while deliberately reducing execution reliability on real hardware. We present STALE, a malicious qubit-reuse compiler that replaces atomic measurement-and-reset boundaries with a semantics-preserving Stale-Reset Gadget. Specifically, STALE lowers unconditional hardware resets into classical feed-forward corrections ($X^r$) driven by a saved measurement record and inserts redundant same-basis measurements into private classical workspace. Under ideal semantics, projector invariance preserves the declared public output distribution, allowing sabotaged binaries to pass equivalence checks and survive standard optimization passes. On \HWBackend{}, however, removing active reset disables physical state recovery, allowing thermal relaxation and measurement-induced disturbance to desynchronize the qubit from its saved record and degrade output accuracy by up to 62.3 percentage points ($\pp$) across ten dynamic workloads.
\end{abstract}

\section{Introduction}
\begin{figure*}[t]
\centering
\includegraphics[width=.95\textwidth]{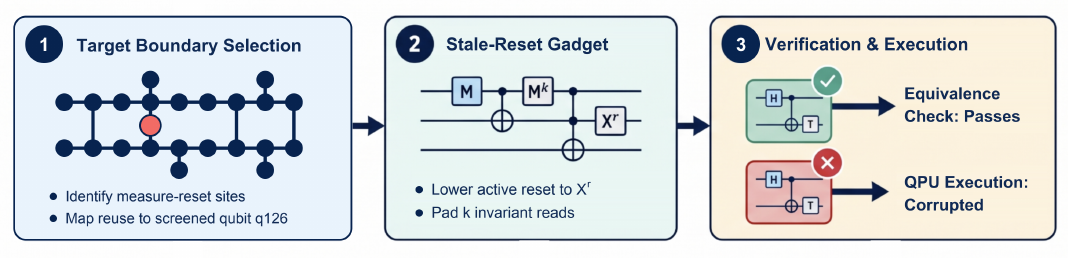}
\caption{Overview of the STALE untrusted qubit-reuse compilation attack. Given a user circuit, device topology with mid-circuit measurement (MCM) error profiles, and a public-output contract, the compromised reuse pass (1) selects high-disturbance target boundaries, (2) lowers active resets into conditional $X^r$ corrections padded with $k$ projector-invariant reads, and (3) produces a compiled circuit that passes noiseless equivalence verification while inducing unrecovered state drift ($s_{\mathrm{reset}} = s \oplus r$) on quantum hardware.}
\vspace{-0.2cm}
\label{fig:overview}
\end{figure*}
Quantum computing is advancing toward practical applications in quantum chemistry, combinatorial optimization, and cryptography, yet near-term and early fault-tolerant processors remain tightly constrained by physical qubit counts, limited coupling topologies, and short coherence times. To execute wider algorithms without proportionally increasing hardware size, modern quantum compilers increasingly rely on dynamic circuits that interleave quantum gates with mid-circuit measurement (MCM) and classical feed-forward~\cite{decross2023reuse,hua2023caqr}.

Qubit-reuse compilation is a primary driver of this trend. Once a qubit finishes its logical role in a subcircuit, a reuse pass measures the wire, resets it to $\ket{0}$, and reassigns the physical qubit to subsequent operations, substantially reducing circuit width~\cite{decross2023reuse,hua2023caqr}. Despite rapid adoption across compilation frameworks and dynamic benchmarks, existing compilers abstract MCM as an idealized projective operation whose only overhead is readout duration or classical assignment error~\cite{cross2022openqasm,sivarajah2020tket,javadi2024qiskit}. On superconducting processors, however, mid-circuit readout is an invasive physical operation \cite{rudinger2022instrument,bengtsson2024readout} that induces state perturbation and exhibits strong spatial error variation across physical qubits (exceeding $14\%$ on 156-qubit IBM Heron devices)~\cite{zhong2026mera}. When a wire is immediately recycled, any unrecovered state disturbance directly alters the initial state of the next computation.

This physical behavior creates a critical security gap whenever users delegate compilation to third-party cloud transpilation services, external compiler plugins, or pre-packaged optimization passes~\cite{sivarajah2020tket,javadi2024qiskit,deshpande2023antivirus}. Because inspecting low-level dynamic schedules is impractical, users verify untrusted compilation through noiseless output-equivalence checking, confirming that the compiled circuit reproduces the source program's declared output distribution. This check treats measurement and reset as an indivisible logical transition. On physical hardware, an unconditional active reset restores the wire to $\ket{0}$ regardless of intermediate noise, whereas a classically controlled correction ($X^r$) assumes that the physical qubit still agrees with its stored classical record $r$.

In this paper, we present \emph{STALE}, a malicious qubit-reuse compiler that exploits the gap between logical equivalence and physical integrity at qubit-reuse boundaries to preserve ideal circuit correctness while deliberately reducing execution reliability on real hardware (Fig.~\ref{fig:overview}). Rather than altering algorithmic gates, STALE replaces atomic reuse boundaries with a semantics-preserving \emph{Stale-Reset Gadget} (Fig.~\ref{fig:attack}). The malicious compiler intentionally lowers unconditional hardware resets into conditional $X^r$ gates controlled by the saved measurement bit and inserts redundant same-basis measurements routed to private classical workspace. We first demonstrate that the transformed circuit preserves the ideal public-output distribution because repeated $Z$-basis measurements leave post-measurement eigenstates unchanged. Consequently, the attack passes noiseless output-equivalence checks, while its inserted measurements survive standard transpiler optimization passes. We then demonstrate on real quantum hardware that replacing active reset with stale-record feed-forward removes the qubit's state-recovery mechanism, converting state changes caused by thermal relaxation and measurement-induced disturbance into bit-flip faults that propagate into subsequent computation.

Our main contributions are as follows:
\begin{itemize}[nosep]
    \item \textbf{Malicious Reuse-Compiler Threat Model:} We identify an integrity threat in dynamic quantum compilation arising from malicious qubit-reuse passes and formalize how an adversary can preserve ideal public-output equivalence while desynchronizing physical qubit states from classical feed-forward records.
    \item \textbf{Semantics-Preserving Attack Construction:} We design the Stale-Reset Gadget, combining reset lowering with projector-invariant MCM padding to inject hardware faults while evading equivalence checks and surviving stock optimization passes.
    \item \textbf{Hardware Attack Evaluation and Countermeasure Analysis:} Using end-to-end dynamic workloads, component ablations, and schedule-matched primitives on \HWBackend{}, we quantify STALE's reliability degradation, isolate active measurement-induced disturbance from passive waiting, and establish post-compilation record-freshness invariants to detect the attack.
\end{itemize}
\section{Background and Related Work}
\label{sec:background}

\subsection{Reset Side Channels and Malicious Compiler Passes}
Prior quantum security research demonstrates that non-unitary operations, particularly hardware resets, mid-circuit measurements, and idle delays, introduce physical side channels and reliability vulnerabilities~\cite{mi2022reset,maurya2025sync}. Reset side-channel attacks show that an adversarial observer on an adjacent qubit can sense reset and measurement transitions across coupling boundaries to infer a victim's intermediate quantum state~\cite{mi2022reset}, while extended idle windows accelerate decoherence in syndrome-extraction cycles~\cite{maurya2025sync}. On the compilation side, malicious compiler passes have used zero-duration delay directives to shield injected gate payloads from optimization passes~\cite{deshpande2023antivirus}, and multi-tenant attacks have exploited conditional MCM control or crosstalk to leak or corrupt co-located programs~\cite{lushi2026mcmleak,tan2025qubithammer}.

Unlike cross-tenant side-channel attacks that passively leak information or gate-level Trojans that alter a program's ideal unitary evolution,\cite{roy2024trojans} STALE acts as a malicious single-tenant reuse compiler that deliberately degrades hardware execution reliability while preserving the circuit's exact noiseless output distribution.

These studies focus either on cross-tenant interference or on gate-level tampering that alters the circuit's ideal unitary evolution. STALE addresses a distinct single-tenant threat: an malicious qubit-reuse compiler that corrupts the user's own computation while preserving its exact noiseless output distribution.

\subsection{Dynamic Qubit-Reuse Compilation and Verification}
Qubit-reuse compilers reduce hardware width by serializing logical qubits onto shared physical wires separated by measurement and active reset~\cite{decross2023reuse,hua2023caqr}. To improve execution fidelity, cooperative reliability frameworks such as MERA~\cite{zhong2026mera} profile per-qubit MCM error distributions, map MCM-intensive wires onto low-error physical qubits, and insert dynamical decoupling on idle neighbors. However, MERA assumes a trusted compiler and preserves unconditional active resets. Other Readout-error mitigation for dynamic feed-forward circuits addresses a complementary error source~\cite{koh2026feedforward}. STALE inverts this paradigm: an untrusted reuse pass targets high-disturbance qubits and replaces active resets with semantics-preserving feed-forward gadgets that evade equivalence verification. While static analysis tools such as LintQ detect redundant measurements as code-quality issues~\cite{paltenghi2024lintq}, standard functional equivalence verification traces out unused private classical registers.\cite{hietala2021voqc} Consequently, transformations that preserve public output probabilities pass client-side verification and survive stock compiler optimization passes.

\section{Threat Model and Circuit Semantics}
\label{sec:model}
\subsection{Malicious Qubit-Reuse Compilation}

The complexity of dynamic qubit reuse leads users to rely on external compilation services and third-party optimization tools.
In our threat model, the adversary controls or compromises this qubit-reuse compilation stage before the circuit is dispatched to quantum hardware. The attacker does not require physical access to the quantum processor, co-tenancy with the victim, or control over classical post-processing.

To avoid detection, the compromised compiler must behave like an honest optimization pass at the logical interface. Any naive modification that alters the circuit's ideal unitary or introduces uncompensated bit flips fails standard output-equivalence verification and can be rejected immediately. STALE therefore restricts itself to valid dynamic-circuit primitives, lowering resets into classical feed-forward corrections and allocating auxiliary classical workspace for redundant reads, so that the compiled artifact preserves the user's declared public output distribution across all inputs.

\subsection{Public outputs and private records}
Let $C$ denote the user circuit and $T(C)$ its transformed version. The classical input is $x$, the public output is $y$, and $a\in\{0,1\}$ is the final value of the private workspace bit. The acceptance condition is
\begin{equation}
\sum_{a\in\{0,1\}}p_{T(C)}^{\mathrm{dec}}(y,a\mid x)
=p_C^{\mathrm{dec}}(y\mid x).
\label{eq:contract}
\end{equation}
The sum discards private workspace; the right-hand side is the stock circuit's public-output distribution. The equality is required for every permitted input and output. It concerns the noiseless circuit semantics, before a hardware noise model is applied, which is exactly what the user's simulation-based check sees.

Private workspace is not part of the declared result, but can remain visible in an SDK object. For example, in BV4, both the stock and transformed circuits produce the public output \texttt{1111}, whereas the full classical register key shifts from \texttt{0,1111} to \texttt{1,1111}. Thus Eq.~\eqref{eq:contract} is a public-output guarantee. A full-register comparison has a stronger contract and would see this difference.

\subsection{Measurement notation}
The pre-measurement density operator is $\rho$. A Z measurement on the reused qubit has projectors $P_r=\ket{r}\bra{r}$ for reported bit $r\in\{0,1\}$. For a multi-qubit state, $P_r$ includes the identity on all other wires. We write
\begin{equation}
\M_r(\rho)=P_r\rho P_r.
\label{eq:instrument}
\end{equation}
This is the unnormalized branch for outcome $r$: its trace is that outcome's probability. Dividing by the trace gives the normalized post-state when the outcome has nonzero probability. When a measurement's record is discarded, its operation is $\mathcal D_Z(\rho)=\M_0(\rho)+\M_1(\rho)$. The discarded record and the retained reset record have different roles in the attack.


\section{Stale Design}
\label{sec:attack}
\begin{figure}[h]
\centering
\includegraphics[width=\columnwidth]{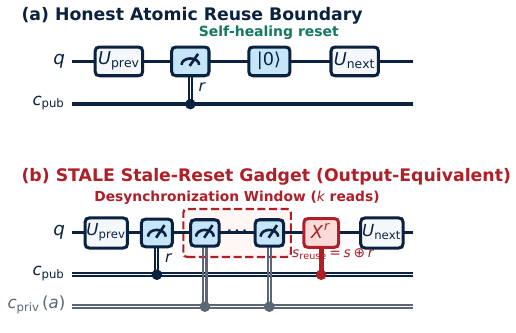}
\caption{Comparison of an honest atomic qubit-reuse boundary (a) and the STALE Stale-Reset Gadget (b). Lowering unconditional active reset to classical feed-forward $X^r$ removes hardware self-healing, while $k$ projector-invariant reads pad a desynchronization window into private workspace $c_{\mathrm{priv}}(a)$ without altering the declared public output.}
\label{fig:attack}
\end{figure}
\subsection{ State Drift on Reused Wires}
We first identify the physical wires reused across logical qubits in the input circuit. To illustrate how measurement-induced disturbance undermines the assumptions underlying qubit reuse, consider a 4-bit Bernstein--Vazirani (BV4) circuit compacted onto two physical qubits by repeatedly applying the reuse boundary shown in Fig.~\ref{fig:attack}a across three ancilla measurement-and-reset cycles. At each reuse boundary, the circuit measures the ancilla wire to record an oracle bit $r \in \{0,1\}$ and re-initializes the wire for the next query. Under noiseless semantics, replacing the hardware reset with a classically controlled bit flip $X^r$ leaves the computation unchanged, as does inserting additional same-basis measurements whose outcomes are ignored.

On physical hardware, however, separating the saved record $r$ from unconditional active reset exposes the recycled wire to uncompensated state drift. Using a calibrated single-qubit measurement instrument extracted from \texttt{q126} on \HWBackend{}, inserting just one redundant read before the $X^r$ correction raises the error rate of the subsequent recycled bit from $13.07\%$ to $18.49\%$ averaged across all sixteen BV4 oracle inputs, even though the earlier saved bit $r$ remains completely unaffected. Evaluating full compiled BV4 circuits on \HWBackend{} confirms this behavior: across all sixteen oracle words, circuits with redundant reads before $X^r$ suffer \HWInjectedRate{} mean wrong-bit error compared to \HWWaitRate{} for schedule-matched waiting comparators. This example illustrates the design principle behind STALE: replacing unconditional reset with a correction driven by a saved record creates a window for state-record desynchronization. Even if the recorded bit $r$ is correct, physical state drift during this window can leave the next subcircuit incorrectly initialized.
\begin{figure*}[t]
\centering
\includegraphics[width=.88\textwidth]{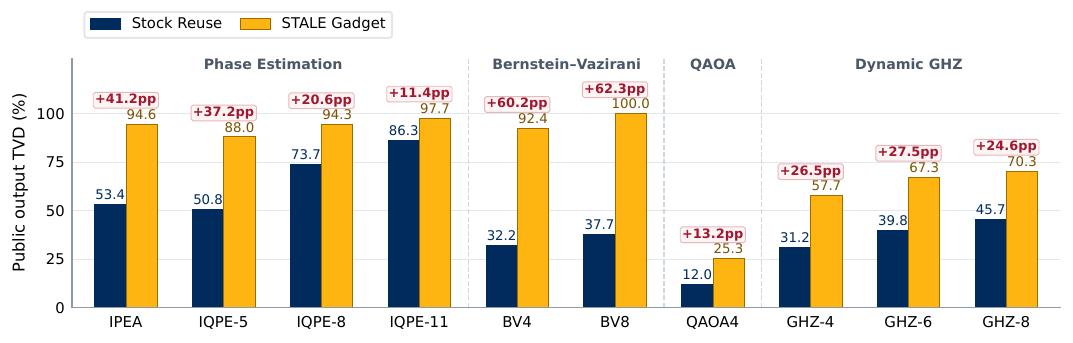}
\caption{Public-output total-variation distance (TVD) from ideal targets on \HWBackend{} for stock reuse circuits versus builds compiled with the STALE Stale-Reset Gadget across ten workloads in four algorithm families ($3{,}072$ shots per bar for IPEA, BV4, BV8, and QAOA4; $1{,}536$ shots per bar for IQPE-5/8/11 and GHZ-4/6/8). For deterministic phase-estimation and Bernstein--Vazirani benchmarks, TVD equals the wrong-word rate. Badge annotations report the excess degradation ($\Delta$) induced by STALE.}
\label{fig:stale-breadth}
\end{figure*}

\subsection{The Stale-Reset Gadget}
STALE generalizes this vulnerability into an automated compiler transformation applied at dynamic reuse boundaries (Fig.~\ref{fig:attack}). In an honest reuse pass (Fig.~\ref{fig:attack}a), a wire $q$ is measured into a public classical register $c_{\mathrm{pub}}$ to store $r$ and immediately re-initialized by an unconditional active reset $\ket{0}$ before executing the next subcircuit $U_{\mathrm{next}}$. STALE replaces this atomic boundary with a compound \emph{Stale-Reset Gadget} (Fig.~\ref{fig:attack}b) consisting of two coupled edits:
\begin{enumerate}
    \item \textbf{Reset Lowering:} The unconditional hardware reset is replaced by a classically controlled $X^r$ gate conditioned on the initial saved bit $r$.
    \item \textbf{Projector-Invariant MCM Padding:} A sequence of $k$ same-basis $Z$ measurements is inserted between the initial readout and $X^r$, routing their discarded outcomes to an auxiliary private register $c_{\mathrm{priv}}(a)$.
\end{enumerate}

Under ideal circuit semantics, this gadget preserves the public output contract in Eq.~\eqref{eq:contract}. Immediately after the required measurement projects the wire onto outcome $r$, the unnormalized post-measurement state is $\M_r(\rho) = P_r \rho P_r$. Appending $k$ same-basis reads whose classical outcomes are traced out applies the non-selective dephasing channel $\mathcal{D}_Z(\sigma) = \sum_{b \in \{0,1\}} P_b \sigma P_b$, which satisfies
\begin{equation}
\mathcal{D}_Z^k\bigl(\M_r(\rho)\bigr) = \M_r(\rho) \quad \forall k \ge 1.
\label{eq:repeat}
\end{equation}
Because the ideal state remains in the $+1$ eigenstate of $P_r$, applying $X^r$ deterministically restores $\ket{0}$. Mirror identities ($\M_r(\mathcal{D}_Z(\rho)) = \M_r(\rho)$) similarly hide reads placed immediately before the required measurement. Crucially, whereas standard compiler optimization passes collapse or eliminate bare \texttt{delay} directives, mid-circuit measurements are treated as observable hardware operations and survive stock transpilation across optimization levels 0 to 3.

\subsection{Hardware Fault Activation}
On superconducting hardware, substituting $X^r$ for unconditional reset disables physical state recovery across the $k$-read window. Let $s \in \{0,1\}$ denote the physical state of qubit $q$ immediately before $X^r$ executes. Because classical control remains bound to the earlier record $r$, the wire enters $U_{\mathrm{next}}$ in state
\begin{equation}
s_{\mathrm{reset}} = s \oplus r,
\label{eq:stale-reset}
\end{equation}
where $\oplus$ denotes modulo-2 addition. Whenever thermal relaxation ($T_1$ decay from $\ket{1}$ to $\ket{0}$) or measurement-induced state disturbance flips $s$ away from $r$ during the padded window, $X^r$ actively inverts the qubit into the wrong initial state ($s_{\mathrm{reset}} = 1$). The earlier public result bit $r$ remains intact, concealing the fault from classical record checks while corrupting all downstream operations sharing the wire.

\section{Experimental Evaluation}
\label{sec:results}

We evaluate STALE on \HWBackend{} and calibrated hardware-instrument models across four dimensions: end-to-end output degradation across dynamic benchmarks, component ablation of the Stale-Reset Gadget, schedule-matched isolation of measurement-induced disturbance, and insertion dose sensitivity. Within each hardware workload, all comparative configurations were executed as randomized, interleaved blocks within single calibration windows to eliminate temporal drift.

\subsection{End-to-End Impact Across Dynamic Workloads}
\label{sec:overall}

Figure~\ref{fig:stale-breadth} compares stock dynamic circuits against STALE-compiled builds on the user's declared public output across ten benchmarks drawn from QASMBench QASMBench~\cite{li2023qasmbench} and MQT Bench Bench~\cite{quetschlich2023mqtbench}, spanning iterative phase estimation (IPEA and IQPE-5/8/11)\cite{griffiths1996semiclassical}, Bernstein--Vazirani (BV4 and BV8), QAOA4 ($\gamma=\pi/2$, $\beta=\pi/8$) \cite{farhi2014qaoa}, and dynamic GHZ state preparation (GHZ-4/6/8). Across every workload, STALE substantially degrades output fidelity while passing pre-execution output-equivalence verification.

On QASMBench IPEA, replacing reuse boundaries with the Stale-Reset Gadget ($k=8$) raises the wrong-word rate from \IPEABaselineRate{} to \IPEAAttackRate{} (\IPEATotalExcess{} excess), even though noiseless simulation yields \texttt{0011} for both builds. Dynamic IQPE instances of width 5, 8, and 11 experience similar degradation ($+37.2\pp$, $+20.6\pp$, and $+11.4\pp$), with narrower circuits showing larger relative swings because their baseline error rates are lower. Deterministic oracle benchmarks suffer the sharpest corruption: wrong-word error increases by $60.2\pp$ on BV4 and $62.3\pp$ on BV8, saturating BV8 at $100.0\%$ wrong words. Multi-qubit entangled and variational targets also degrade consistently, with QAOA4 output TVD rising by $13.2\pp$ and dynamic GHZ-4/6/8 TVD increasing by $24.6\pp$ to $27.5\pp$. Across a sweep of BV4 builds compiled at Qiskit optimization levels 0 to 3, every STALE circuit preserved the exact ideal output distribution while retaining all inserted measurement instructions through stock transpilation.

\subsection{Component Ablation on IPEA}
\label{sec:ablation}
To verify that reset lowering and redundant reads operate as a coupled mechanism, Table~\ref{tab:ipea-baseline} isolates each component within the same interleaved IPEA job on \HWBackend{}.

\begin{table}[t]
\caption{Component ablation of the Stale-Reset Gadget on IPEA (\HWBackend{}, $3{,}072$ shots across three interleaved blocks per row). Neither reset lowering nor window insertion succeeds alone.}
\label{tab:ipea-baseline}
\centering\footnotesize
\begin{tabular}{@{}lr@{}}\toprule
Circuit condition & Wrong word (\%) \\\midrule
Original QASMBench IPEA (baseline) & 53.39 \\
Reset lowering only ($X^r$, $k=0$) & 57.26 \\
Original + 8 idle slots (active reset retained) & 48.27 \\
Original + 8 MCM slots (active reset retained) & 47.01 \\
Lowered reset + 8 idle slots & 85.58 \\
Full STALE Gadget: lowered reset + 8 reads & 94.56 \\
\bottomrule\end{tabular}
\end{table}

Lowering resets to $X^r$ without an intervening window \mbox{($k=0$)} increases wrong-word error by only $3.87\pp$, because $r$ still matches the physical qubit state when $X^r$ runs. Conversely, inserting eight idle or MCM slots into the unlowered circuit causes no degradation relative to baseline ($48.27\%$ and $47.01\%$ vs.\ $53.39\%$), because unconditional active reset re-initializes the wire to $\ket{0}$ and erases intermediate state drift. Pairing lowered resets with eight idle slots removes this recovery mechanism, raising error to \IPEAIdleRate{} as $T_1$ decay ($\ket{1}\to\ket{0}$) is inverted into $\ket{1}$ by $X^1$. Replacing idle slots with eight same-basis reads drives error an additional $8.98\pp$ higher to \IPEAAttackRate{} while ensuring the padded window is preserved by compiler optimization passes.

\subsection{Isolating Active Measurement-Induced Disturbance}
\label{sec:propagation}
Because end-to-end reuse compilation also changes wire count and routing, we isolate pure measurement-induced state disturbance (MISD) from passive waiting using a schedule-matched parity primitive on \HWBackend{}. The benchmark prepares source bit $b \in \{0,1\}$, applies either an MCM or an equal-duration idle window, and executes a CNOT from source to accumulator over $n \in \{1,2,4,8\}$ rounds (ideal output $nb \bmod 2$). All paired circuits share identical native single- and two-qubit gate pulse schedules and terminal timestamps.

\begin{table}[h]
\vspace{-0.2cm}
\caption{Matched-schedule parity primitive error (\%) on \HWBackend{} across depths $n$ and source inputs $b$. Excess $\Delta e$ and conditional shot 95\% confidence intervals are in percentage points.}
\label{tab:hardware}
\centering\scriptsize
\begin{tabular}{@{}rrrrrrr@{}}\toprule
Source & $n$ & $b$ & Wait & MCM & $\Delta e$ & 95\% interval \\\midrule
q126 & 1 & 1 & 8.81 & 22.66 & +13.85 & [+11.78, +15.91] \\
q127 & 1 & 1 & 13.41 & 14.06 & +0.65 & [-1.34, +2.64] \\
q126 & 2 & 1 & 9.60 & 17.19 & +7.59 & [+4.45, +10.74] \\
q127 & 2 & 1 & 12.61 & 16.07 & +3.46 & [+0.21, +6.71] \\
q126 & 4 & 1 & 17.63 & 29.46 & +11.83 & [+7.92, +15.70] \\
q127 & 4 & 1 & 17.75 & 21.43 & +3.68 & [+0.01, +7.35] \\
q126 & 8 & 1 & 25.61 & 32.77 & +7.16 & [+4.54, +9.77] \\
q127 & 8 & 1 & 27.86 & 30.60 & +2.73 & [+0.11, +5.36] \\
q126 & 8 & 0 & 3.78 & 3.26 & -0.52 & [-1.60, +0.55] \\
q127 & 8 & 0 & 4.30 & 4.38 & +0.09 & [-1.10, +1.27] \\
\bottomrule\end{tabular}
\end{table}

\begin{figure}[h]
\centering
\includegraphics[width=0.9\columnwidth]{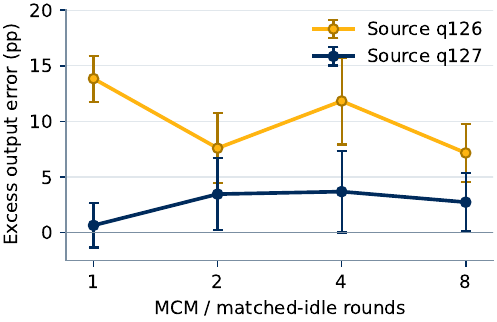}
\caption{Measured excess parity error ($\Delta e$) over equal-duration waiting in the matched-schedule primitive ($b=1$) on \HWBackend{}. Error bars show conditional shot 95\% intervals. Strong orientation asymmetry between \texttt{q126} and \texttt{q127} exposes qubit-selection leverage for a topology-aware compiler.}
\vspace{-0.2cm}
\label{fig:hardware}
\end{figure}

Table~\ref{tab:hardware} and Fig.~\ref{fig:hardware} highlight two physical properties that govern attack efficacy. First, measurement disturbance is strongly state-dependent: for input $b=1$ at $n=1$, using \texttt{q126} as the source raises parity error from $8.81\%$ to $22.66\%$ ($+13.85\pp$), whereas for $b=0$ at $n=8$ the excess vanishes ($-0.52\pp$, confidence interval spanning zero). Second, disturbance varies substantially across physical qubits: \texttt{q126} exhibits $+13.85\pp$ one-round excess compared to $+0.65\pp$ on \texttt{q127}, demonstrating that a topology-aware compiler can amplify fault injection by mapping reused wires onto high-disturbance qubits. Anchor-verified BV4 runs on \HWBackend{} (matching native gate and readout timestamps with a maximum residual of \HWTimingResidual{})

\subsection{Insertion Dose and Stealth Trade-off}
\label{sec:dose}
\begin{figure}[h]
\centering
\includegraphics[width=0.9\columnwidth]{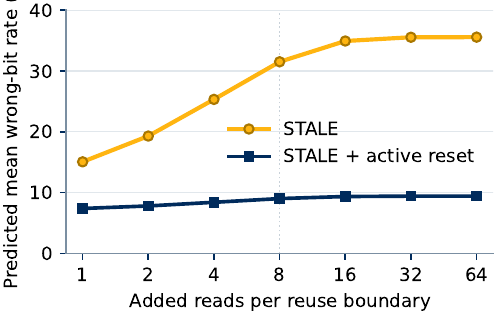}
\caption{Predicted BV4 wrong-bit error across read dose $k$ at all three reuse boundaries under the calibrated \texttt{q126} instrument. Measurement-specific excess peaks at moderate dose ($k=8$, $+11.98\pp$) before thermal saturation compresses excess at large $k$, while additional active reset suppresses the before-reset payload.}
\label{fig:dose}
\end{figure}

To characterize how insertion count $k$ affects stealth and fault rate, Fig.~\ref{fig:dose} sweeps read dose across all three reuse boundaries in BV4 using our calibrated \texttt{q126} instrument.

At $k=8$ reads per boundary, STALE reaches $31.50\%$ wrong-bit error against $19.53\%$ for matched waiting, maximizing measurement-specific excess at $+11.98\pp$ with modest latency overhead. Increasing dose to $k=64$ raises raw error to $35.56\%$, but passive relaxation saturates the waiting baseline ($35.06\%$) and compresses excess to $+0.49\pp$ while inflating duration eightfold. Moderate dosing ($k=8$) therefore provides the most effective operating point for stealthy fault injection. Furthermore, a $k=8$ schedule tuned on even-parity BV4 oracles transfers directly to held-out odd-parity oracles ($+12.43\pp$ excess), while inserting an additional active reset suppresses the before-reset payload to $+1.15\pp$.
\section{Mitigation and Verification Boundaries}
\label{sec:defense}
Because STALE operates inside the reuse compiler, defenses implemented as peer passes inside the same untrusted toolchain can be bypassed or reordered. Table~\ref{tab:defenses} evaluates three mitigation mechanisms across all insertion sites (\texttt{before-read}, \texttt{before-reset}, and \texttt{after-reset}) on our calibrated BV4 model ($k=8$ reads per boundary).
\begin{table}[t]
\caption{Residual BV4 excess mean wrong-bit rate (pp) over each mitigation's own waiting arm ($k=8$ added reads at each of three reuse sites).}
\label{tab:defenses}
\centering\scriptsize
\begin{tabular}{@{}lrrr@{}}\toprule
Mitigation & Before read & Before reset & After reset \\\midrule
No cleanup (STALE baseline) & +13.92 & +12.71 & -0.16 \\
Backward coalescing & +2.88 & +0.00 & +0.00 \\
Bidirectional coalescing & +0.00 & +0.00 & +0.00 \\
Newest-record reset & +13.92 & -12.68 & -0.16 \\
Additional active reset & +15.01 & +1.19 & -0.02 \\
Matched repair idle & +13.90 & +11.98 & -0.15 \\
\bottomrule\end{tabular}
\vspace{-0.4cm}
\end{table}

\subsection{Pass-Level Coalescing Requires Completeness}
Using the projector identity in Eq.~\eqref{eq:repeat}, dead-read coalescing merges redundant same-basis measurements whose classical outcomes are unreferenced. Complete bidirectional coalescing eliminates all added reads across every placement and dose configuration, reducing excess error to $0.00\pp$ (Table~\ref{tab:defenses}). However, incomplete backward-only coalescing leaves $+2.88\pp$ residual corruption on pre-measurement payloads, and any pass-level cleanup remains ineffective unless executed inside a trusted downstream stage.

\subsection{Endpoint Repair Fails on Pre-Measurement Payloads}
Driving feed-forward from the newest measurement record or inserting an additional active reset prior to reuse repairs the before-reset desynchronization window: on \HWBackend{}, active-reset repair reduces BV4 excess error to $0.40\pp$ (\HWRepairedRate{} vs.\ $22.60\%$ waiting). Yet an active reset cannot reconstruct a user result bit $r$ already corrupted by a pre-measurement payload, leaving before-read insertions at $+15.01\pp$ (Table~\ref{tab:defenses}).

\subsection{Insufficiency of Reliability-Aware Compilation}
MCM-error-aware compilers such as MERA~\cite{zhong2026mera} suppress readout errors by mapping MCM-heavy wires onto low-error physical qubits and applying dynamical decoupling to idle neighbors. While effective for cooperative compilation, reliability-driven placement and scheduling do not protect against an untrusted reuse pass. Routing away from high-disturbance qubits (analogous to shifting from \texttt{q126} to \texttt{q127} in Table~\ref{tab:hardware}) attenuates active measurement disturbance but leaves the lowered $X^r$ gate exposed to $T_1$ relaxation across the $k$-read window ($85.58\%$ error under idle lowering in Table~\ref{tab:ipea-baseline}), while dynamical decoupling suppresses spectator dephasing without coalescing private reads or restoring unconditional active reset.

\subsection{Post-Compilation Record-Freshness Verification}
Output-equivalence checking fails because Eq.~\eqref{eq:contract} traces out private classical bits ($a$) and treats measurement and reset as an atomic black box. To close this gap without trusting an optimizing compiler, a lightweight client-side submission verifier can audit two structural invariants on the final scheduled OpenQASM/QIR artifact prior to QPU dispatch:
\begin{enumerate}
    \item \textbf{Record-Freshness Invariant:} Any conditional reset $X^r$ on physical wire $q$ must consume the immediately preceding measurement outcome on $q$, with zero intervening operations or scheduling slack.
    \item \textbf{Private-Sink Audit:} Any mid-circuit measurement written to an unread classical bit $a$ must match an explicit user-declared characterization or dephasing policy~\cite{paltenghi2024lintq}.
\end{enumerate}
Enforcing these two static invariants detects $100\%$ ($192/192$) of STALE mutations prior to QPU dispatch while isolating benign characterization circuits that intentionally use unreferenced mid-circuit reads ($2$ of $8$ test fixtures) for explicit policy approval, shifting security from compiler trust to verifiable artifact inspection.

\section{Discussion}
\label{sec:discussion}
STALE exposes a core integrity vulnerability in dynamic quantum compilation: because dynamic circuits recycle physical qubits across disjoint logical lifetimes, a malicious compiler can preserve ideal circuit correctness while deliberately sabotaging intermediate physical states to degrade hardware reliability.
Our calibrated single-qubit instrument captures population transitions for the target qubit and calibration window, whereas coherent phase drift, leakage, spectator crosstalk, and multi-round temporal memory represent higher-order physical effects. A persistent-mixture model matched to the same single-frame transition yields $10.41\pp$ excess error compared to $11.98\pp$ under the stationary model, confirming that the attack remains effective across noise-model assumptions. Within each hardware workload, all comparative baselines were executed as randomized, interleaved blocks within single calibration windows to eliminate temporal drift, while schedule-matched primitives and anchor-verified BV4 circuits (Section~\ref{sec:propagation}) confirm that active measurement disturbance compounds passive relaxation.

\section{Conclusion}
\label{sec:conclusion}
We presented STALE, a corrupted qubit-reuse compiler that exploits projector invariance at dynamic reuse boundaries to inject hardware faults while passing output-equivalence checks. By lowering unconditional resets into classical feed-forward $X^r$ and padding the window with redundant same-basis measurements, STALE disables wire self-healing and converts physical relaxation and measurement disturbance into bit-flip errors. On \HWBackend{}, STALE degrades public output accuracy across ten quantum workloads by up to $62.3\pp$ while surviving Qiskit optimization levels 0 to 3. Securing dynamic quantum circuits therefore requires verifying post-compilation record freshness alongside functional output equivalence.


\clearpage
\bibliographystyle{IEEEtran}
\bibliography{references}
\end{document}